\documentclass{raa}

\usepackage{graphicx,times}
\usepackage{natbib}
\usepackage{amssymb,amsmath}
\usepackage{booktabs}
\usepackage{array}
\usepackage{indentfirst}
\bibpunct{(}{)}{;}{a}{}{,}
\usepackage[pagebackref=true]{hyperref}

\graphicspath{{figures/}}

\newcommand{\Aacc}{A_{\rm acc}}
\newcommand{\Aoms}{A_{\rm oms}}
\newcommand{\Tobs}{T_{\rm obs}}

\hypersetup{pdfsubject={Research in Astronomy and Astrophysics, 27:045004 (2027); DOI: 10.1088/1674-4527/aeae0c; CSTR: 32081.14.RAA.aeae0c}}

\renewcommand{\makeheadbox}{}

\begin{document}

\title{Learning Instrumental Noise Profiles in Signal-confusion Scenarios for Space-based Gravitational-wave Detectors}
\date{}

\setcounter{page}{1}

\author{Dingkai Zhang
  \inst{1,2,3}
\and He Wang
  \inst{1,2}\thanks{E-mail: \href{mailto:hewang@ucas.ac.cn}{hewang@ucas.ac.cn}}
}

\institute{International Centre for Theoretical Physics Asia-Pacific (ICTP-AP),
University of Chinese Academy of Sciences (UCAS), Beijing, China\\
\and
Taiji Laboratory for Gravitational Wave Universe (Beijing/Hangzhou),
University of Chinese Academy of Sciences (UCAS), Beijing, China\\
\and
School of Physics, South China Normal University,
Guangzhou 510006, China}

\abstract{
Space-based gravitational-wave observations in the millihertz band will be
signal dominated rather than noise dominated. Tens of millions of Galactic
binaries overlap into a confusion foreground that contaminates instrumental-noise
spectra and leaves no genuinely signal-free interval. We study instrumental-noise
estimation with a simulated one-year Taiji data set containing approximately
$4.5\times10^{7}$ Galactic binaries. A population-level conditional normalizing
flow generates statistically fresh training populations, and a
frequency-bin-shared convolutional network predicts their total foreground in
TDI-2.0 $A/E$ data. Overlap--discard inference supplies a full-band subtraction
residual. We formulate its inference with a Whittle likelihood for the full
complex $A/E$ spectral covariance, including the unequal-arm cross-spectrum,
together with a shared six-knot multiplicative spline for smooth residual-model
mismatch. The retained validation gives
$\log_{10}\Aacc=-14.535^{+0.011}_{-0.011}$ and
$\log_{10}\Aoms=-11.105^{+0.011}_{-0.012}$, consistent with the injected values
within about one standard deviation. The stored posterior corrections displayed
here span $0.85$--$1.31$, corresponding to smooth PSD adjustments of
$-15\%$ to $+31\%$ that are propagated into the noise uncertainty.
}

\authorrunning{D. Zhang \& H. Wang}
\titlerunning{Instrumental Noise in Signal Confusion}

\maketitle

\section{Introduction}
\label{sec:introduction}

Space-based gravitational-wave observatories such as LISA, Taiji, and TianQin
will open the millihertz band, where the data stream is expected to be signal
dominated rather than noise dominated
\citep{AmaroSeoane2017,Colpi2024,HuWu2017,Ruan2020,Luo2021,Luo2016}.
Compact Galactic binaries are the most numerous sources in this band
\citep{Nelemans2001,Korol2017}. Only a small fraction can be separated
individually; the rest overlap into an anisotropic and annually modulated
foreground that dominates the instrumental floor over roughly
$0.3$--$3\ {\rm mHz}$
\citep{Timpano2006,CornishRobson2017,Robson2019,Karnesis2021}. Its unresolved
power changes the apparent spectral baseline, masks modest departures from the
design sensitivity, and makes the measured spectrum a mixture of astrophysical
and instrumental contributions.

This signal-confusion regime creates a basic obstacle for instrumental-noise
characterization. A periodogram of the measured data contains both the
instrumental power spectral density (PSD) and Galactic power, and there is no
truly signal-free millihertz interval from which the instrumental PSD can be
measured directly. Treating the full periodogram as noise biases the inferred
acceleration- and optical-metrology-noise amplitudes, whereas masking the most
confused frequencies discards much of the information that distinguishes their
spectral shapes. Reliable estimates of $\Aacc$ and $\Aoms$ are needed to verify
the mission noise budget, diagnose changes in instrumental performance, recover
the detector sensitivity, and provide calibrated inverse-noise weighting for
subsequent gravitational-wave analyses.

Traditional instrumental-noise characterization exploits the different
responses of gravitational waves and instrumental disturbances in time delay
interferometry (TDI) observables. Signal-insensitive or null-like combinations can constrain
in-flight noise auto- and cross-spectra without requiring a signal-free science
band, subject to assumptions about the residual gravitational-wave response
\citep{SylvestreTinto2003,AdamsCornish2010}. Physical, parametric noise spectra
can instead be included in Bayesian likelihoods and inferred jointly with
stochastic and Galactic spectral components
\citep{AdamsCornish2010,AdamsCornish2014}. More flexible semiparametric spectral
models use splines for broadband structure, together with explicit line
components where needed; BayesLine provides a ground-based example of this
strategy \citep{LittenbergCornish2015}.

At source level, blocked Bayesian searches can identify and regress overlapping
Galactic binaries \citep{CrowderCornish2007}. Modern global analyses alternate
source and detector-noise blocks and return individual-source posteriors and
catalogs while accounting for the unresolved foreground
\citep{LittenbergCornish2023,Lackeos2023}. These source-resolved approaches
provide physical interpretation that a population-level foreground estimate
does not, but the very large number of overlapping binaries makes the complete
inference problem high dimensional.

Taken together, existing approaches range from TDI-based noise diagnostics and
flexible spectral inference to increasingly comprehensive source-resolved
global analyses, in which instrumental noise is inferred jointly with
astrophysical components. While these methods provide rich source-level
information and a unified physical interpretation, explicit source-by-source
modeling of a very large population of overlapping binaries can impose a
substantial computational and inference burden because of the many source
degrees of freedom involved.

For the narrower instrumental-noise objective pursued here, however, complete
individual-source recovery is not required: the relevant nuisance quantity is
the total Galactic foreground realization that must be removed or accounted for
before the instrumental spectrum can be inferred. We therefore adopt a
complementary population-level strategy that directly targets this summed
contribution for removal without making complete source-by-source reconstruction
a prerequisite for the downstream noise inference; it is not a replacement for
global fitting. A conditional normalizing flow generates statistically fresh training
populations \citep{RezendeMohamed2015,Durkan2019,Papamakarios2021}, and a
frequency-bin-shared convolutional network predicts their summed foreground.
This learned target is aligned directly with the downstream analysis: its
subtraction yields a residual that is analyzed with the physical unequal-arm
TDI-2.0 noise model, the full complex $A/E$ covariance, a Whittle likelihood,
and Markov chain Monte Carlo (MCMC). Neither learned component returns $\Aacc$ or $\Aoms$. Learning is thus
applied to the high-complexity foreground morphology, while the interpretable
noise amplitudes remain parameters of the physical likelihood. This interface
provides a route to noise characterization without assuming that masking
reveals a signal-free frequency interval, although it does not provide the
individual-source posteriors or catalogs supplied by global analyses.

Predictive accuracy alone is not sufficient for precision noise inference: an
unquantified percent-level subtraction residual can be mistaken for a change in
the physical noise spectrum. We therefore couple the Taiji $A/E$ cross-spectral-density model to a shared
smooth multiplicative spline, following the logic of semiparametric spectral
models \citep{LittenbergCornish2015,Edwards2015}. The spline is inferred jointly
with the physical amplitudes from the same residual pair. It parameterizes
smooth residual-model mismatch and propagates that discrepancy into the
posterior rather than treating the learned foreground as exact.

This work combines population-based generation of Galactic foregrounds,
overlap--discard prediction across the complete learning band, and a
spline-corrected Whittle likelihood using the full complex $A/E$ covariance for
$\Aacc$ and $\Aoms$. We test the foreground procedure on an independent one-year
Taiji realization and retain the completed posterior and spectral
diagnostics as the quantitative validation.

The paper is organized as follows. Section~\ref{sec:data} defines the simulated
observation, TDI channels, physical noise model, and Galactic foreground.
Section~\ref{sec:training-data} describes training-data generation.
Section~\ref{sec:network} presents the subtraction network and its objective.
Section~\ref{sec:inference} gives the full-band inference and instrumental-noise
results. Section~\ref{sec:discussion} discusses their interpretation,
limitations, and extensions. The appendices collect the normalizing-flow
architecture, network layers, and production settings.

\section{Simulated Data and Instrumental-noise Model}
\label{sec:data}

\subsection{Taiji Observation and TDI Channels}
\label{sec:tdi}

We consider one continuous Taiji observation of duration
$\Tobs=3.154\times10^{7}\ {\rm s}$, sampled at $\Delta t=15\ {\rm s}$. The
analysis uses the one-sided frequency grid
\begin{equation}
  f_k=k\Delta f,\qquad
  \Delta f=\frac{1}{\Tobs}\simeq3.171\times10^{-8}\ {\rm Hz},
  \label{eq:frequency-grid}
\end{equation}
with approximately $1.05\times10^{6}$ positive-frequency bins and a Nyquist
frequency near $33\ {\rm mHz}$.

We use second-generation time-delay-interferometry (TDI-2.0) Michelson
combinations $X,Y,Z$ for unequal, orbit-derived arm lengths
\citep{TintoArmstrong1999,TintoDhurandhar2021,Vallisneri2005}. The six one-way
light-travel times are obtained from a numerical Taiji orbit in the ecliptic
frame and summarized by their mission means. The quasi-orthogonal channels are
\begin{equation}
  A=\frac{Z-X}{\sqrt{2}},\qquad
  E=\frac{X-2Y+Z}{\sqrt{6}},
  \label{eq:a-e-channels}
\end{equation}
following \citet{Prince2002}. The foreground network uses both complex $A$ and
$E$ spectra. The comparatively signal-insensitive $T$ channel is not used in
this study.

\subsection{Instrumental-noise Model}
\label{sec:noise-model}

The instrumental model has two amplitude parameters: the test-mass
acceleration-noise amplitude spectral density (ASD) $\Aacc$ and the
optical-metrology-noise ASD $\Aoms$. Their injected design values are
\begin{equation}
 \Aacc=3\times10^{-15}\ {\rm m\,s^{-2}\,Hz^{-1/2}},\qquad
 \Aoms=8\times10^{-12}\ {\rm m\,Hz^{-1/2}}.
 \label{eq:noise-truth}
\end{equation}

In the fractional-frequency-difference convention implemented in the
Triangle-Simulator toolkit (hereafter Triangle)
\citep{Du2026,TriangleSimulator2025}, the corresponding one-link acceleration
and optical-metrology PSDs are
\begin{align}
 u_0(f)&=\frac{2\pi fL_0}{c},\qquad L_0=3\times10^9\ {\rm m},\nonumber\\
 S_a(f;\Aacc)&=
 \left(\frac{\Aacc L_0}{u_0(f)c^2}\right)^2
 \left[1+\left(\frac{0.4\ {\rm mHz}}{f}\right)^2\right]
 \left[1+\left(\frac{f}{8\ {\rm mHz}}\right)^4\right],\nonumber\\
 S_o(f;\Aoms)&=
 \left(\frac{u_0(f)\Aoms}{L_0}\right)^2
 \left[1+\left(\frac{2\ {\rm mHz}}{f}\right)^4\right].
 \label{eq:link-noise-psds}
\end{align}
These expressions square the physical ASDs and apply the Taiji frequency
shaping in the Triangle implementation. The nominal $L_0$ cancels algebraically
in this fractional-frequency normalization and does not impose an equal-arm
approximation on the subsequent TDI transfer.

Triangle combines these one-link spectra with the six orbit-derived one-way
delays $\tau_{ij}=L_{ij}/c$ to calculate the full unequal-arm TDI-2.0 $X/Y/Z$
spectral covariance, including its auto- and cross-spectra. Writing the
$X/Y/Z\rightarrow A/E$ transformation of Equation~(\ref{eq:a-e-channels}) as
\begin{equation}
 \begin{aligned}
 \mathbf M_{AE}
 &=\begin{pmatrix}
    -1/\sqrt{2} & 0 & 1/\sqrt{2}\\
    1/\sqrt{6} & -2/\sqrt{6} & 1/\sqrt{6}
   \end{pmatrix},\\
 \mathbf C_n(f;\boldsymbol\theta_n)
 &=\mathbf M_{AE}\mathbf C_{XYZ}(f;\boldsymbol\theta_n)
   \mathbf M_{AE}^{\dagger}\\
 &=\begin{pmatrix}
    S_A(f) & S_{AE}(f)\\
    S_{AE}^{*}(f) & S_E(f)
   \end{pmatrix},\\
 \boldsymbol\theta_n
 &=(\log_{10}\Aacc,\log_{10}\Aoms).
 \end{aligned}
 \label{eq:ae-csd}
\end{equation}
The covariance $\mathbf C_{XYZ}$, and hence $S_A$, $S_E$, and $S_{AE}$, is
completely determined by the two physical amplitudes through the one-link
spectra and the unequal-arm TDI-2.0 transfer functions. The unequal one-way
delays introduce frequency-dependent complex phases, so the $A/E$ channels
need not remain strictly noise-orthogonal: $S_{AE}$ generally need not vanish
and may carry a complex phase. Equal-arm special relations such as $S_A=S_E$ or
$S_{AE}=0$ are not imposed in the production model
\citep{Du2026,Ren2023,TriangleSimulator2025}.

The spectra $S_A(f)$, $S_E(f)$, and $S_{AE}(f)$ are not independently
prescribed in the simulation and are not additional sampled functions; they
are jointly determined by $\Aacc$ and $\Aoms$ through the Triangle unequal-arm
TDI-2.0 noise model. For the retained one-year evaluation, the complete
analytic $A/E$ covariance is evaluated on the Fourier grid and a correlated
complex frequency-domain realization is generated by covariance factorization,

\begin{equation}
 \widetilde{\mathbf n}_k=
 \frac{\mathbf L_k\mathbf z_k}{\sqrt{2\Delta f}},\qquad
 \mathbf C_n(f_k)=\mathbf L_k\mathbf L_k^{\dagger},\qquad
 \mathbb E[\mathbf z_k\mathbf z_k^{\dagger}]=\mathbf I,
 \label{eq:noise-draw}
\end{equation}
so that
$\mathbb E[2\Delta f\,\widetilde{\mathbf n}_k
\widetilde{\mathbf n}_k^{\dagger}]=\mathbf C_n(f_k)$.

\subsection{Galactic-binary Foreground}
\label{sec:foreground}

The foreground is based on the Taiji Data Challenge II catalog containing
approximately $4.5\times10^{7}$ Galactic binaries \citep{Du2026,Ren2023}. Each
binary is described by frequency $f_0$, frequency derivative $\dot f_0$,
amplitude $\mathcal{A}$, inclination $\iota$, ecliptic latitude $\beta$,
ecliptic longitude $\lambda$, initial phase $\phi_0$, and polarization angle
$\psi$. The learning target is the total foreground, so no division at a
signal-to-noise threshold is applied.

\begin{figure}[!htbp]
\centering
\includegraphics[width=0.96\textwidth]{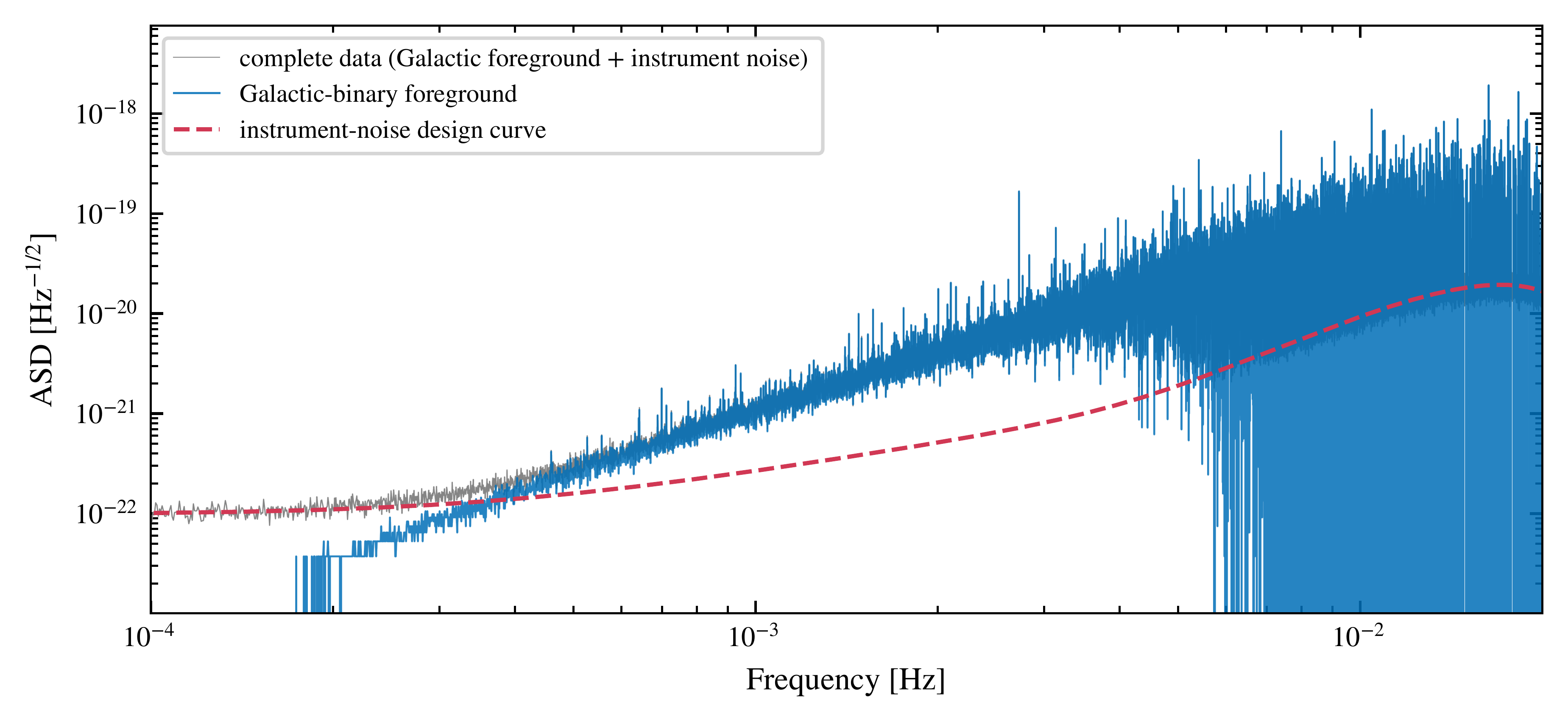}
\caption{ASD of the simulated one-year Taiji $A$ channel.
The complete data (gray) are the Galactic-binary foreground plus a
frequency-domain instrumental-noise realization. The foreground alone is shown
in blue and the unequal-arm instrument design curve in red. All three curves
are computed from the production foreground file and analytic noise model; the
display uses block-mean power decimation.}
\label{fig:noise-overview}
\end{figure}

Frequency-domain binary signals are generated with GBGPU and mapped through the
same unequal-arm TDI-2.0 response
\citep{CornishLittenberg2007,Katz2022,TriangleSimulator2025}. The complete data
used here contain only this Galactic foreground and an instrumental-noise
realization. Figure~\ref{fig:noise-overview} shows the $A$-channel ASD. Galactic power dominates the smooth instrument design
curve through the confusion band, and the dense line forest leaves no clean
millihertz interval for a direct instrumental-noise estimate.

\section{Training-data Generation}
\label{sec:training-data}

\begin{figure}[!htbp]
\centering
\includegraphics[width=0.95\textwidth]{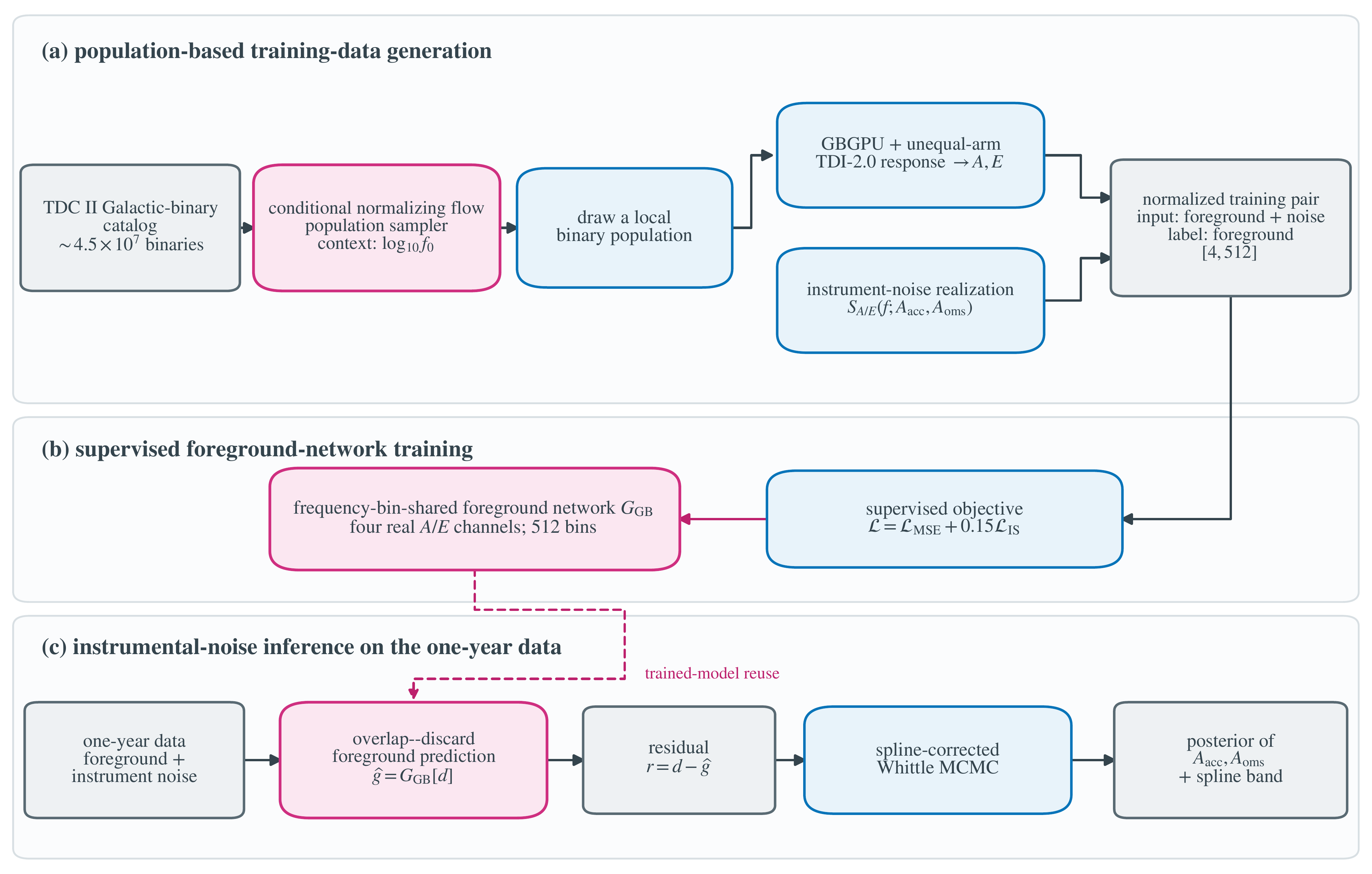}
\caption{Noise-only analysis workflow. Population-based simulations produce
512-bin training pairs, and one frequency-bin-shared network predicts the total
Galactic foreground. The implemented inference branch continues through the
subtraction residual and spline-corrected full-$A/E$ covariance Whittle MCMC.
Dashed magenta flow denotes reuse of the trained network.}
\label{fig:pipeline}
\end{figure}

The training generator converts a population model into normalized
foreground-plus-noise segments. Figure~\ref{fig:pipeline} summarizes the
complete noise-estimation path. A conditional flow supplies fresh local binary
populations, the Taiji response produces complex $A/E$ foregrounds, and
independent instrument realizations form supervised input--label pairs. After
training, the network is reused without adjustment in the year-long
overlap--discard pass, whose residual enters the spline-corrected full
$A/E$ covariance Whittle formulation.

\subsection{Spectral Segmentation}
\label{sec:segmentation}

Training and inference operate on short spectral segments. This limits memory
use, permits large mixed-frequency batches, and exploits the slow variation of
local foreground statistics. A segment must also cover the largest expected
frequency drift and orbital sideband support of a Galactic double white dwarf;
the upper mass scale is set by the white-dwarf limit
\citep{Chandrasekhar1931}. We use $N_{\rm bin}=512$ bins, corresponding to
$512\Delta f\simeq1.62\times10^{-5}\ {\rm Hz}$.

The foreground-learning band is
$[f_{\min},f_{\max}]=[2.416\times10^{-4},2.0\times10^{-2}]\ {\rm Hz}$.
It is tiled by contiguous 512-bin segments during data generation. Segments
whose centers lie between $2.4\times10^{-4}$ and $2.0\times10^{-3}\ {\rm Hz}$
are selected with twice the probability of the others, increasing coverage of
the confusion-dominated range.

\subsection{Population-level Conditional Normalizing Flow}
\label{sec:flow}

Rather than repeatedly drawing from a fixed list of binaries, we model the
catalog distribution and resample it. The conditional flow represents
\begin{equation}
 \boldsymbol z=
 \left(200\log_{10}\dot f_0,\,
 \log_{10}\mathcal{A},\,\cos\iota,\,\sin\beta,\,
 \sin\lambda,\,\cos\lambda\right),
 \label{eq:flow-features}
\end{equation}
conditioned on standardized $c=\log_{10}f_0$. The two-component longitude
embedding respects periodicity. The architecture is a 16-step composition of
LU-decomposed linear layers, activation normalization, and rational-quadratic
spline coupling transforms \citep{Durkan2019,Nflows2020}; Appendix~A gives the
details.

At sampling time, the features are transformed back according to
\begin{equation}
 \dot f_0=10^{z_1/200},\quad
 \mathcal{A}=10^{z_2},\quad
 \iota=\arccos z_3,\quad
 \beta=\arcsin z_4,\quad
 \lambda=\operatorname{atan2}(z_5,z_6)\bmod 2\pi .
 \label{eq:flow-inverse}
\end{equation}
The extrinsic phases are drawn as
$\phi_0\sim\mathcal{U}(0,2\pi)$ and
$\psi\sim\mathcal{U}(0,\pi)$. Frequencies are sampled log-uniformly within the
padded segment, leaving the conditional flow to determine the frequency
dependence of the remaining binary properties.

\subsection{Per-segment Source Counts and Padding}
\label{sec:counts}

For a padded segment $[f_a,f_b]$, let $N_{\rm ref}$ be the number of catalog
binaries in that interval. The simulated count is
\begin{equation}
 N=\max\!\left\{0,\operatorname{round}\!\left[
 \mathcal{U}\!\left(N_{\rm ref}-2\sqrt{N_{\rm ref}},
 N_{\rm ref}+2\sqrt{N_{\rm ref}}\right)\right]\right\}.
 \label{eq:count-jitter}
\end{equation}
This Poisson-like fluctuation changes the local density between realizations.
Together with continuous flow sampling, it prevents two examples from sharing
the same population even when their central frequencies agree.

Signals just outside a segment can leak into it through orbital sidebands. The
lower sampling edge is therefore extended by
\begin{equation}
\delta f_{\rm pad}=
\begin{cases}
1.5\times10^{-5}\ {\rm Hz}, & f_a<3\ {\rm mHz},\\
1.0\times10^{-4}\ {\rm Hz}, & 3\ {\rm mHz}\le f_a<10\ {\rm mHz},\\
5.0\times10^{-4}\ {\rm Hz}, & f_a\ge10\ {\rm mHz}.
\end{cases}
\label{eq:bleed-padding}
\end{equation}
The increasing padding follows the growth of detector-modulation sidebands
with carrier frequency. Signals are accumulated in batches of 5000 and cropped
back to the requested 512 bins.

\subsection{Sample Assembly and Normalization}
\label{sec:sample-assembly}

Let $\widetilde g_c$ be the summed foreground and $\widetilde n_c$ a
channel-marginal noise draw statistically independent from the foreground in
channel $c\in\{A,E\}$. The input is
$\widetilde d_c=\widetilde g_c+\widetilde n_c$. Each channel is normalized by
one segment-level scalar,
\begin{equation}
 \nu_c=\left\langle|\widetilde d_c(f_k)|\right\rangle_k,\qquad
 \overline d_c=\widetilde d_c/\nu_c,\qquad
 \overline g_c=\widetilde g_c/\nu_c .
 \label{eq:normalization}
\end{equation}
This is amplitude normalization rather than per-frequency whitening. The
network tensors are
\begin{equation}
 \boldsymbol x=[\Re\overline d_A,\Im\overline d_A,
 \Re\overline d_E,\Im\overline d_E],\qquad
 \boldsymbol y=[\Re\overline g_A,\Im\overline g_A,
 \Re\overline g_E,\Im\overline g_E].
 \label{eq:tensor-packing}
\end{equation}
Each sample also stores the exact noise draw, analytic PSD, normalization
factors, segment location, and population count. These metadata define the
noise-consistency objective and permit exact restoration of physical units.

\begin{figure}[!htbp]
\centering
\includegraphics[width=0.96\textwidth]{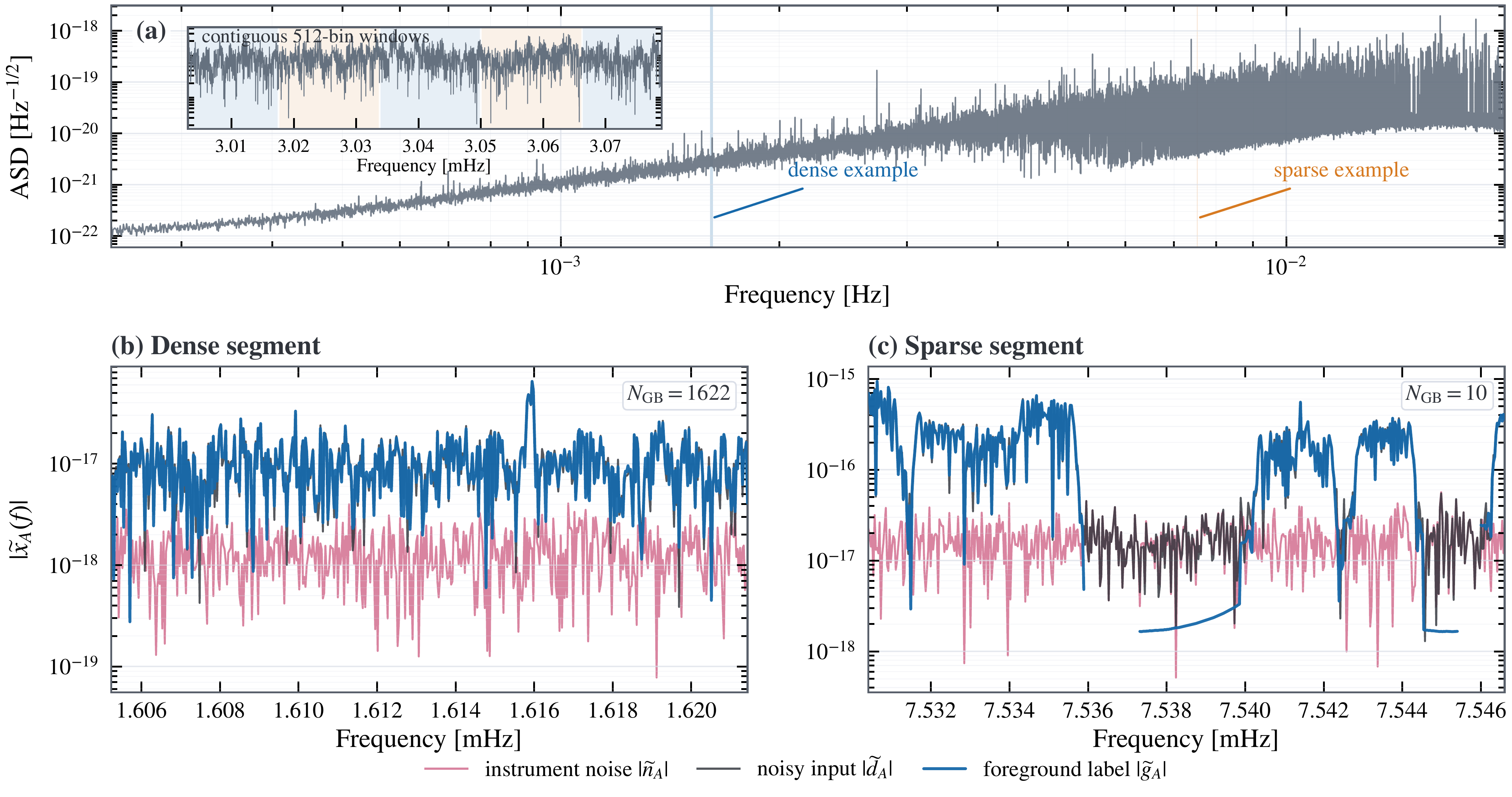}
\caption{Training-data anatomy. Panel (a) shows the complete $A$-channel data
over the learning band and the contiguous 512-bin tiling. Panels (b) and (c)
show catalog-derived dense and sparse examples, respectively, assembled as
$\widetilde d_A=\widetilde g_A+\widetilde n_A$: noisy input (gray),
foreground label (blue), and instrument-noise realization (pink). The plotted
intervals contain $N_{\rm GB}=1622$ and 10 Galactic binaries, respectively,
counted by their catalog carrier frequencies; orbital modulation can spread
each response across multiple frequency bins.}
\label{fig:training-anatomy}
\end{figure}

Figure~\ref{fig:training-anatomy} displays the band tiling and two
catalog-derived segments assembled with the same input--label construction.
The corresponding 512-bin intervals contain 1622 and 10 Galactic binaries,
respectively, as counted from their carrier frequencies in the one-year
population catalog. The dense foreground blends many contributions, whereas
the sparse foreground leaves isolated response supports.

\begin{figure}[!htbp]
\centering
\includegraphics[width=0.96\textwidth]{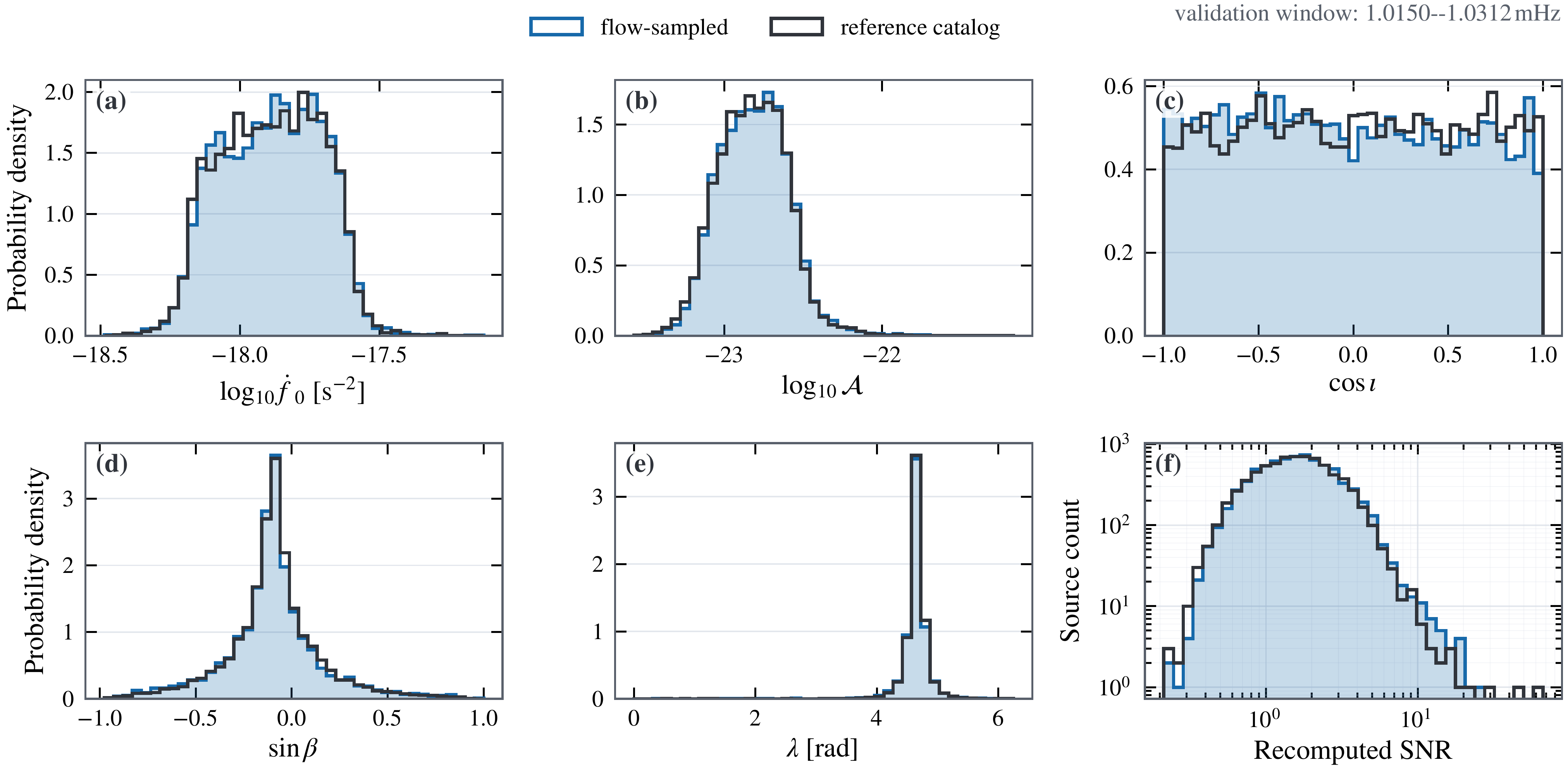}
\caption{Validation of the population-level foreground sampler in a
representative confusion-band segment. The first five panels compare
flow-sampled binary-property marginals (blue) with the reference catalog
(dark gray). The last panel compares signal-to-noise ratios recomputed through the
same GBGPU and unequal-arm TDI-2.0 chain used for training-data generation.}
\label{fig:flow-validation}
\end{figure}

We validate the combined population sampler at both ends of the generation
chain. Figure~\ref{fig:flow-validation} compares flow-drawn and reference
populations in a representative segment near $1\ {\rm mHz}$. The sampled
physical distributions agree with the catalog marginals, and recomputation
through the identical unequal-arm response produces a consistent
signal-to-noise distribution over the unresolved and bright tails.

\section{Foreground-subtraction Network}
\label{sec:network}

\subsection{Network Architecture}
\label{sec:architecture}

\begin{figure}[!htbp]
\centering
\includegraphics[width=0.96\textwidth]{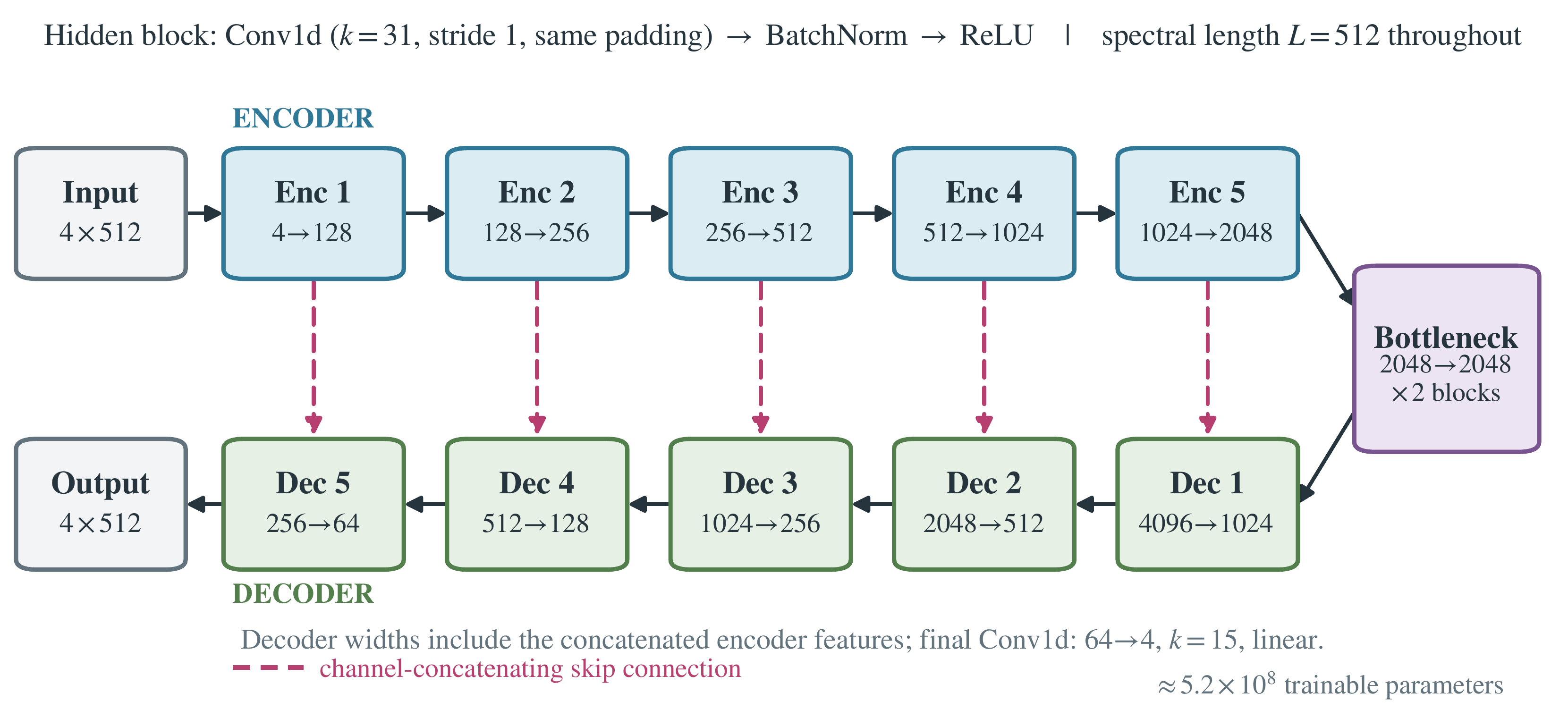}
\caption{Frequency-bin-shared foreground network. A complex $A/E$ segment
enters as four real channels of length 512. Constant-length convolutional
encoder and decoder blocks are joined by channel-concatenating skip
connections, and the output is the four-channel total-foreground prediction.}
\label{fig:architecture}
\end{figure}

The foreground model $G_{\rm GB}$ is a one-dimensional convolutional
encoder--decoder with skip connections, inspired by U-Net
\citep{Ronneberger2015}. All convolutions use stride 1 and the same padding, so the
sequence length remains 512; the hierarchy is in channel width rather than
spectral resolution. Each hidden block is
Conv1d$(k=31)$--BatchNorm--ReLU. The encoder widths are
$128,256,512,1024,2048$, followed by two bottleneck blocks at 2048 channels.
The decoder widths are $1024,512,256,128,64$, with channel concatenation from
the matching encoder block. A final linear convolution with $k=15$ maps back
to the four foreground channels. The receptive field spans the full segment
and the network contains approximately $5.2\times10^8$ trainable parameters.
Figure~\ref{fig:architecture} gives the schematic, and Appendix~B lists every
layer.

Because the input is normalized per segment and every operation is
convolutional, one set of weights serves the entire band. Absolute frequency is
not passed explicitly; the flow-generated training set exposes the network to
the frequency-dependent changes in density, amplitude, and sideband
morphology.

\subsection{Training Objective}
\label{sec:objective}

The objective combines foreground reconstruction and residual-power
calibration,
\begin{equation}
 \mathcal{L}=\mathcal{L}_{\rm MSE}
 +\lambda\mathcal{L}_{\rm IS},\qquad \lambda=0.15.
 \label{eq:loss}
\end{equation}
The first term is the mean squared error
$\mathcal{L}_{\rm MSE}=\langle(\widehat{\boldsymbol y}-\boldsymbol y)^2\rangle$
over four channels. For the second term, define the normalized residual
$\boldsymbol r=\boldsymbol x-\widehat{\boldsymbol y}$. Its complex energy and
the energy of the actual normalized noise draw are averaged in $J=8$
sub-bands of 64 bins,
\begin{equation}
 R_{c,j}=\left\langle|r_c|^2\right\rangle_j,\qquad
 T_{c,j}=\left\langle|\overline n_c|^2\right\rangle_j .
 \label{eq:is-blocks}
\end{equation}
They are compared with the Itakura--Saito divergence
\citep{ItakuraSaito1968,Fevotte2009},
\begin{equation}
 \mathcal{L}_{\rm IS}=\frac{1}{2J}\sum_{c,j}
 \left[\frac{R_{c,j}}{T_{c,j}}-
 \ln\!\left(\frac{R_{c,j}}{T_{c,j}}\right)-1\right].
 \label{eq:is-loss}
\end{equation}
This multiplicative measure penalizes both foreground left in the residual and
instrument noise absorbed by the prediction. Using the realized noise energy
as $T_{c,j}$ prevents finite-segment periodogram fluctuations from being
mistaken for a systematic PSD offset.

\subsection{Training Protocol}
\label{sec:training-protocol}

Offline samples are streamed with replacement so each batch of 128 combines
random segments across the band; the tensor shape is $[128,4,512]$. We use Adam
with learning rate $10^{-3}$, gradient-norm clipping at 1.0, and bfloat16
autocast for at least $2.4\times10^4$ optimization steps. Because binary
properties and counts are resampled continuously, the generator supplies fresh
realizations instead of a finite repeated catalog. Generalization is evaluated
on an independently assembled full-band dataset that was not used for
training.

\section{Instrumental-noise Inference and Results}
\label{sec:inference}

\subsection{Full-band Inference with Overlap--discard Windows}
\label{sec:overlap-discard}

The trained 512-bin model is swept across the year-long spectrum. Convolutional
edge predictions are less reliable, so 51 bins are discarded on each side of
every window. Consecutive windows advance by
$512-2\times51=410$ bins, and only the central 410 predictions are retained.
Reflection padding ensures that each analyzed frequency receives one accepted
prediction. Every window is independently normalized by
Equation~(\ref{eq:normalization}), predicted, and returned to physical units.
This produces
\begin{equation}
 \widehat g_c(f)=G_{\rm GB}[d_A,d_E]_c,\qquad
 r_c(f)=d_c(f)-\widehat g_c(f),\quad c\in\{A,E\}.
 \label{eq:full-residual}
\end{equation}
The network is applied above $f_{\min}=2.416\times10^{-4}\ {\rm Hz}$. In
the interval $10^{-4}\ {\rm Hz}\le f<f_{\min}$, where the simulated Galactic
contribution is negligible, the raw data are retained as the residual. The evaluation
foreground and instrument realization are independent of the training
examples.

\subsection{Foreground Prediction Across Source Densities}
\label{sec:density-results}

\begin{figure}[!htbp]
\centering
\includegraphics[width=0.96\textwidth]{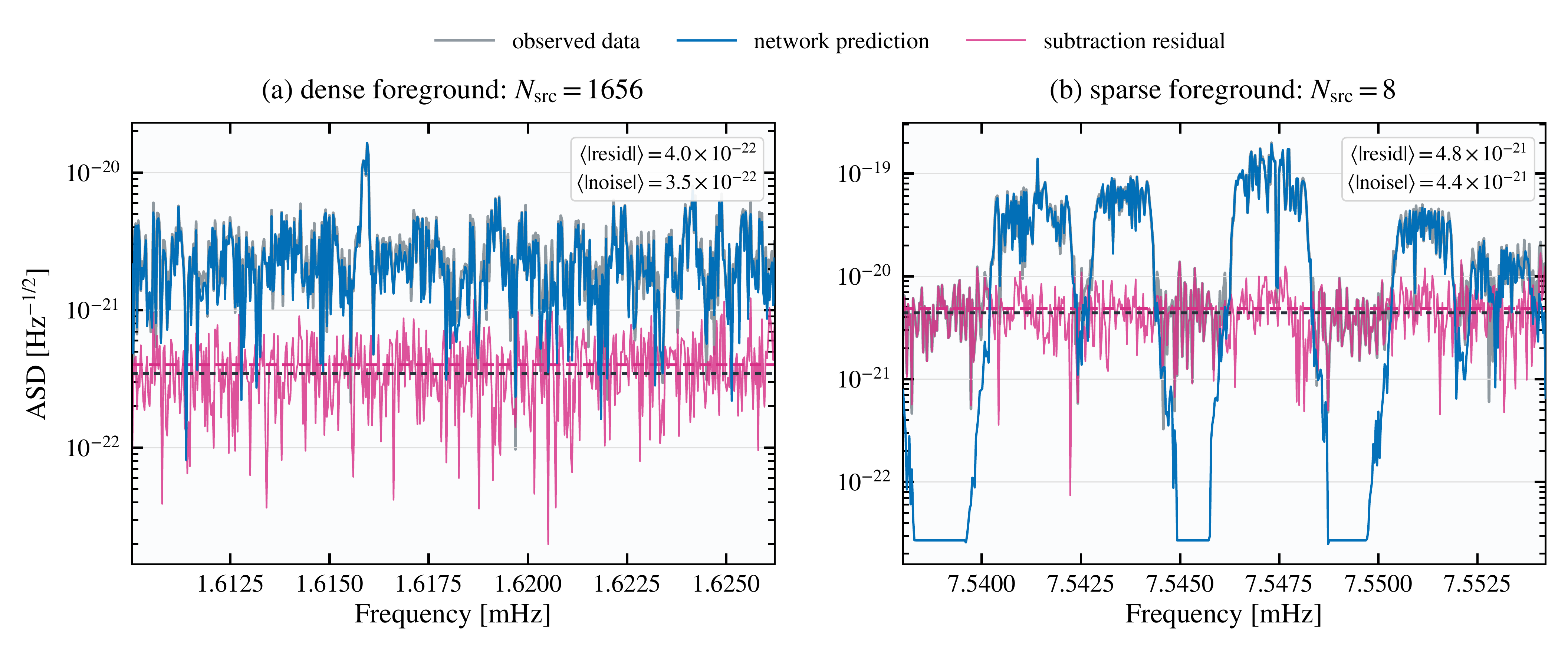}
\caption{Foreground prediction in dense and sparse segments. Gray is the
complete $A$-channel input, blue the network foreground prediction, and
magenta the subtraction residual. Dotted lines compare mean residual and
realized-noise ASD. The same network is used for 1656 binaries in panel (a) and
eight in panel (b).}
\label{fig:density-prediction}
\end{figure}

Figure~\ref{fig:density-prediction} tests one set of weights at two extremes.
The dense interval $[1.610,1.626]\ {\rm mHz}$ contains 1656 catalog binaries.
Its mean residual ASD is $4.0\times10^{-22}\ {\rm Hz}^{-1/2}$, compared with a
mean realized-noise ASD of $3.5\times10^{-22}\ {\rm Hz}^{-1/2}$; the residual
is noise dominated with approximately 15\% excess amplitude. The mean
foreground reconstruction error is $5.0\times10^{-22}\ {\rm Hz}^{-1/2}$.

The sparse interval $[7.538,7.554]\ {\rm mHz}$ contains eight bright binaries,
whose peaks reach approximately 45 times the local mean noise. Its residual and
realized-noise ASDs are $4.8\times10^{-21}$ and
$4.4\times10^{-21}\ {\rm Hz}^{-1/2}$, respectively, a difference of about
10\%. Thus one network covers more than two orders of magnitude in local
binary density without band-specific adjustment.

\subsection{Spline-corrected Whittle Likelihood}
\label{sec:whittle}

We write the complex foreground-subtracted residual at frequency $f_k$ as
\begin{equation}
 \mathbf r_k=\bigl(r_A(f_k),r_E(f_k)\bigr)^{\mathsf T}.
 \label{eq:ae-residual}
\end{equation}
The physical matrix $\mathbf C_n$ is given by Equation~(\ref{eq:ae-csd}). We
infer $\boldsymbol\theta_n=(\log_{10}\Aacc,\log_{10}\Aoms)$ jointly with six
spline ordinates $\boldsymbol\eta=\{y_m\}_{m=1}^{6}$ through
\begin{align}
 q(f;\boldsymbol\eta)&=10^{s(\log_{10}f;\boldsymbol\eta)},\\
 \mathbf C_{\rm eff}(f;\boldsymbol\theta_n,\boldsymbol\eta)
 &=q(f;\boldsymbol\eta)\,\mathbf C_n(f;\boldsymbol\theta_n),
 \label{eq:effective-psd}\\
 s(u;\boldsymbol\eta)
 &=\operatorname{CubicSpline}\!\left(\{u_m\},\{y_m\}\right)(u).
 \label{eq:spline}
\end{align}
The same scalar correction therefore multiplies $S_A$, $S_E$, and the complex
$S_{AE}$, preserving the physical coherence and positive definiteness of the
Hermitian covariance. The six knots $u_m$ are equally spaced in log frequency
over the inference band, using the default not-a-knot cubic spline.

Up to a parameter-independent constant, the implemented full-covariance
Whittle log-likelihood \citep{Whittle1957} is
\begin{equation}
 \ln\mathcal{L}_{AE}
 =-\frac{1}{2}\sum_{f_k\in\mathcal{F}}
 \left[\ln\det\mathbf C_{{\rm eff},k}
 +2\Delta f\,\mathbf r_k^{\dagger}
 \mathbf C_{{\rm eff},k}^{-1}\mathbf r_k\right],
 \qquad
 \mathcal{F}=\{f:10^{-5}<f<1.5\times10^{-2}\ {\rm Hz}\}.
 \label{eq:whittle}
\end{equation}
The physical priors are uniform over
$\log_{10}\Aacc\in(-16,-13)$ and
$\log_{10}\Aoms\in(-13,-9)$. Each knot ordinate is restricted to
$|y_m|<0.15$ and is regularized by
\begin{equation}
 \ln\pi(\boldsymbol\eta)\supset
 -\frac{1}{2}\sum_m\left(\frac{y_m}{0.05}\right)^2
 -\frac{1}{2}\sum_m
 \left(\frac{y_{m+1}-y_m}{0.05}\right)^2 .
 \label{eq:spline-prior}
\end{equation}
Thus the multiplicative correction is centered on unity at the knots, and
adjacent knots are encouraged to vary smoothly. The $\pm0.15$ box applies to
the ordinates themselves; cubic interpolation is not additionally clipped
between knots.

The spline represents any smooth residual-model mismatch, including imperfect
foreground subtraction, rather than a separately identified physical component.
Its limited resolution and zero-centered regularization reduce degeneracy with
the matrix-valued unequal-arm TDI noise response. Posterior support at an
ordinate boundary would flag an inadequate effective model. The
eight-dimensional configuration uses the affine-invariant ensemble algorithm
\citep{GoodmanWeare2010,ForemanMackey2013}; the fixed settings are listed in
Appendix~\ref{app:parameters}.

\subsection{Spectral Reconstruction}
\label{sec:spectral-reconstruction}

\begin{figure}[!htbp]
\centering
\includegraphics[width=0.96\textwidth]{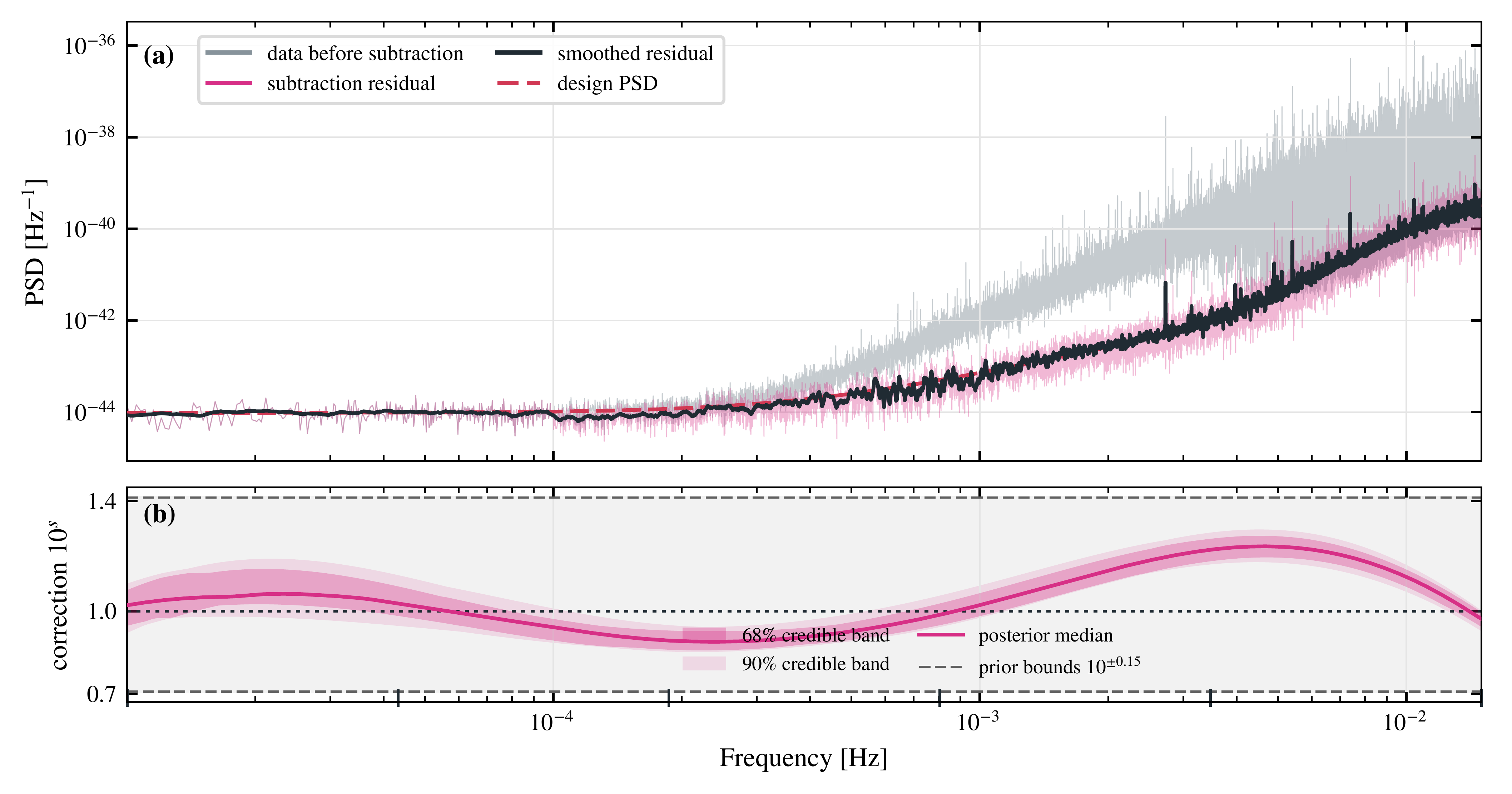}
\caption{$A$-channel spectral diagnostic. Top: raw data and residual periodograms, the smoothed residual, and the
Taiji design PSD. Bottom: the median and central 68\% and 90\% envelopes formed
from the stored multiplicative-spline draws; ticks mark the six knot frequencies
and dashed lines show the values corresponding to the knot-ordinate bounds.}
\label{fig:spectral-reconstruction}
\end{figure}

Figure~\ref{fig:spectral-reconstruction} shows the $A$-channel spectral
diagnostic. It compares the raw-data periodogram, the post-subtraction
residual, its smoothed representation, and the design PSD. Foreground subtraction returns
the residual to the instrumental scale across the inference band. The stored
posterior transfer-function draws displayed in the lower panel span
$0.85$--$1.31$. In PSD units, this corresponds to displayed smooth corrections
of approximately $-15\%$ to $+31\%$. The range quantifies the residual-model
discrepancy represented by those draws; it is not a unique decomposition of
network error from every other possible spectral mismatch. The reconstructed
spectrum follows the design shape over roughly three decades in frequency.

\subsection{Instrumental-noise Posteriors}
\label{sec:noise-posteriors}

The MCMC samples only the two physical noise amplitudes $\Aacc$ and $\Aoms$
(together with the six discrepancy-spline ordinates). At every parameter sample,
Equation~(\ref{eq:ae-csd}) maps those two amplitudes to the complete $A/E$
spectral covariance, including $S_A$, $S_E$, and the complex $S_{AE}$; these
three spectra are not additional sampled functions. Consequently, both channel
powers and their complex cross-channel information enter the likelihood.

\begin{figure}[!htbp]
\centering
\includegraphics[width=0.62\textwidth]{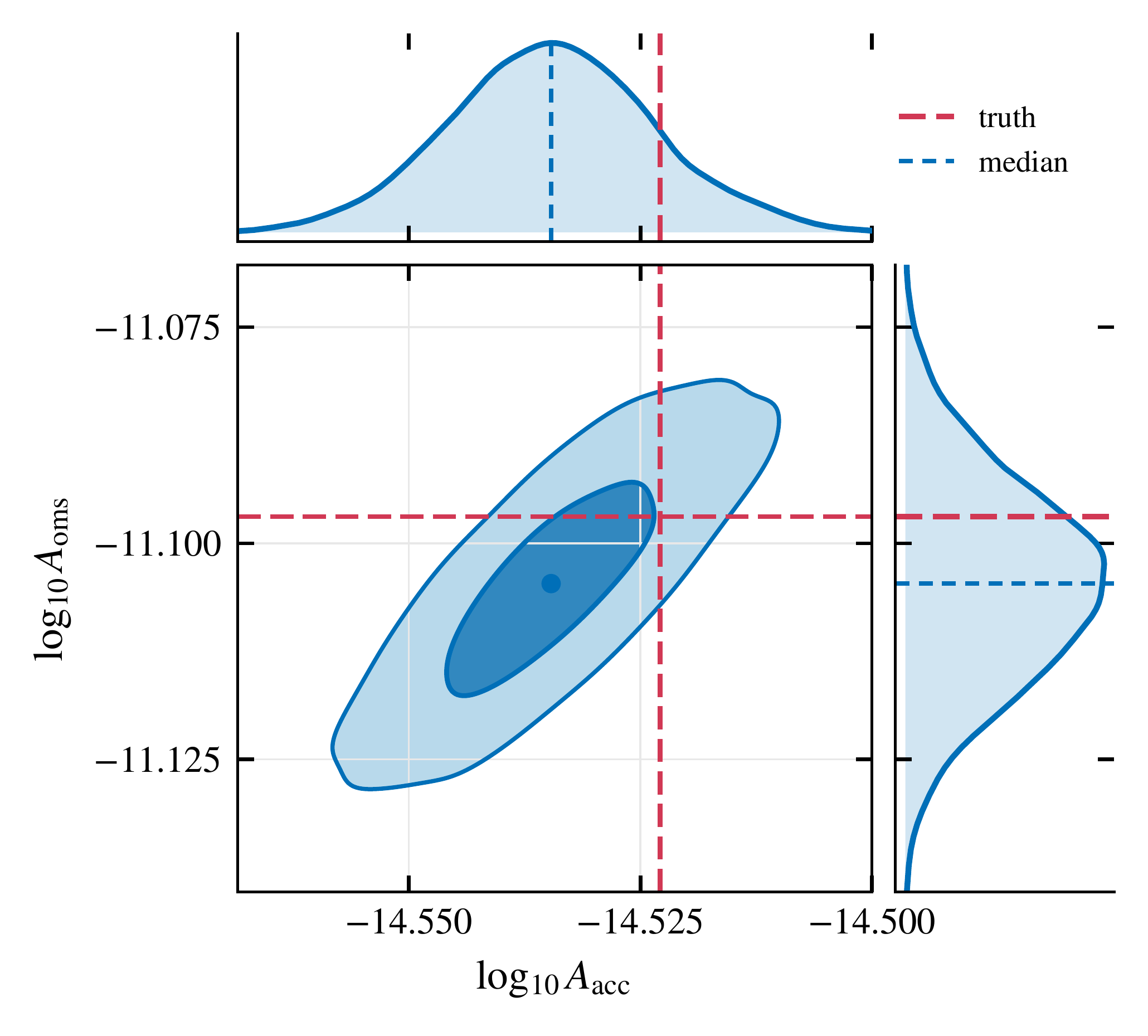}
\caption{Posterior of the physical instrumental-noise amplitudes. Red lines mark the injected truth;
blue contours enclose the 39.3\% and 86.5\% two-dimensional credible regions.}
\label{fig:noise-posteriors}
\end{figure}

The physical-amplitude posterior is shown in Figure~\ref{fig:noise-posteriors}. The marginalized
results are
\begin{equation}
 \log_{10}\Aacc=-14.535^{+0.011}_{-0.011},\qquad
 \log_{10}\Aoms=-11.105^{+0.011}_{-0.012}.
 \label{eq:noise-results}
\end{equation}
The injected logarithmic amplitudes are $-14.523$ and $-11.097$,
respectively. They are recovered within approximately $1.1\sigma$ and
$0.7\sigma$.
The characteristic one-sigma scale of 0.011 dex corresponds to
about 2.5\% in amplitude for this one-year realization.

Taken together, the full-band subtraction and Whittle
validation recover both physical Taiji noise amplitudes within about one
standard deviation.
The network reduces the Galactic foreground to near the
realized-noise level in dense and sparse intervals, while the displayed spline
corrections span a
$-15\%$ to $+31\%$ PSD adjustment and carry smooth
residual-model mismatch into the amplitude posterior. The procedure therefore
estimates instrumental noise in a confusion-dominated band without assuming a
perfectly known foreground.

\section{Discussion}
\label{sec:discussion}

The foreground model never sees source parameters at inference time; it maps
data morphology to foreground content. Its training distribution is
generative---a population-level flow conditioned on frequency---so the model is
regularized toward the statistics of the Galactic population rather than any
particular realization. This is the key design choice: it converts an
intractable $\mathcal{O}(10^7)$-source resolution problem into a one-shot
conditional prediction problem, at the price of answering a weaker question
(the total foreground realization rather than individual source catalogs). For
the present analysis, that total foreground is the quantity needed to expose
the residual instrumental spectrum.

Traditional source-resolved and global-fit methods retain clear advantages:
they provide individual-source posteriors and catalogs, enable source-level
physical interpretation, and can jointly update multiple gravitational-wave
source classes and detector noise within one analysis
\citep{CrowderCornish2007,LittenbergCornish2023,Lackeos2023}. Their corresponding
challenge in the Galactic-confusion regime is a high-dimensional stochastic
inference problem with many overlapping signals. The present method is a
complementary population-level approach, not a replacement for global fitting.

For the narrower instrumental-noise problem considered here, this
population-level formulation offers three practical methodological advantages.
First, instrumental-noise inference can proceed without requiring a complete
individual-source catalog as a prerequisite. A complete source-level
reconstruction would require handling the many source degrees of freedom in the
large overlapping-binary population; the present formulation instead directly
targets their summed contribution, the nuisance component needed by the
downstream noise analysis. Second, the learned target is
aligned directly with the nuisance component required by the downstream
likelihood: the data are mapped to a total-foreground prediction, whose
subtraction residual in Equation~(\ref{eq:full-residual}) is analyzed with the
physical instrumental-noise model. Third, the learned foreground estimate is
not treated as exact. Smooth residual-model discrepancy, including possible
foreground-subtraction mismatch, is parameterized by the multiplicative spline
of Equations~(\ref{eq:effective-psd}) and~(\ref{eq:spline}), inferred jointly
with the physical noise amplitudes, and propagated into their posterior. This
prevents the learned subtraction from entering precision instrumental-noise
inference as an unquantified deterministic correction.

This role division defines a hybrid framework: the conditional normalizing flow
generates statistically fresh Galactic populations for training, and the
convolutional network predicts the total foreground in the complex $A/E$
channels, whereas neither learned component directly estimates $\Aacc$ or
$\Aoms$. After foreground subtraction, those amplitudes remain the
low-dimensional physical parameters in a Bayesian analysis based on the
unequal-arm TDI-2.0 noise model, the full complex $A/E$ covariance, the Whittle
likelihood, and MCMC, with the spline discrepancy inferred jointly. The network
therefore handles the high-complexity population-level
foreground morphology, while the final scientifically interpretable quantities
remain in the physical likelihood. This interface provides a route to
instrumental-noise characterization in the signal-confusion regime even when
masking cannot expose a clean frequency interval from which the instrumental
PSD can be read directly.

The reported tests support these methodological roles within the retained
realization. One set of learned weights is reused without band-specific
retraining in the dense and sparse intervals, which contain 1656 and eight
binaries and differ by more than two orders of magnitude in local source
density. The stored spline corrections span $-15\%$ to $+31\%$ in PSD, making
the modeled smooth residual discrepancy visible rather than hidden, although
they do not uniquely decompose network error from other spectral mismatch.
With this discrepancy propagated, both injected physical amplitudes are
recovered within about one standard deviation. Here ``calibratable machine
learning'' thus has a concrete meaning: the network supplies a deterministic
foreground estimate, while an inferable discrepancy model carries smooth
residual uncertainty into a conventional physical posterior. These results
show that, for the tested realization, the residual error of the population-level
foreground estimate is sufficiently accounted for to support the downstream
instrumental-noise inference.

Several simplifications should be kept in mind when interpreting the results. 
Correlations induced by imperfect subtraction are absorbed only on
smooth scales by the spline rather than modeled as covariance. The
instrumental noise is stationary and Gaussian, with a known spectral shape up
to two amplitudes; data gaps, glitches, and non-stationarity are not yet
included. The foreground population is drawn from the same flow family used in
training, so population mismatch, such as a different Galactic model, remains
an open robustness question, partially mitigated by the stochastic source
counts and continuous resampling. Finally, only one noise realization is
analyzed; population-level validation over many realizations is left for
future work.

Natural extensions include conditioning the foreground model on time to
capture the annual modulation of the Galactic signal and enable
time--frequency subtraction; replacing the point foreground prediction by a
distributional output so that foreground uncertainty propagates into
Equation~(\ref{eq:whittle}); and integrating the model as a component of a full
Taiji global-fit prototype, where it can initialize the Galactic-binary block,
act as a surrogate for the confusion component, and validate the residuals of
classical samplers. Extending the analysis to data that also contain massive
black hole binaries (MBHBs), extreme-mass-ratio inspirals (EMRIs), or a
stochastic gravitational-wave background (SGWB) is deferred to future work.

\begin{acknowledgements}
This work is supported by the National Key Research and Development Program of
China under grant No.~2021YFC2203004, and by the National Natural Science
Foundation of China (NSFC, grant Nos.~12547104 and No.~12405076). We thank the
Taiji Scientific Collaboration for the Taiji Data Challenge II simulation
environment and the Triangle toolkit. The implementation of the training and
noise-inference pipeline is available at
\url{https://github.com/zhang-dingkai/taiji-foreground-subtraction}.
\end{acknowledgements}

\appendix
\renewcommand{\thetable}{\Alph{section}.\arabic{table}}

\section{Conditional Normalizing-flow Architecture}
\label{app:flow}

The conditional flow models the six-dimensional vector in
Equation~(\ref{eq:flow-features}) given standardized
$c=\log_{10}f_0$. Features and context are standardized with their catalog
means and variances. The transform is a composition of 16 steps. Each step
contains an identity-initialized LU-decomposed invertible linear layer, an
activation-normalization layer, and a piecewise rational-quadratic coupling
transform with alternating binary masks. Each spline has 128 bins and linear
tails with bound 10. The conditioner is a residual network with 256 hidden
units, six residual blocks, GELU activations, no batch normalization, and no
dropout; the context enters every conditioner. The base distribution is a
six-dimensional standard normal. Sampling is performed in batches of
$10^4$ contexts.

\section{Network Layer Table}
\label{app:network}
\setcounter{table}{0}

Table~\ref{tab:network-layers} summarizes the layer specifications of the
foreground-subtraction network, including the input and output channel counts
at each stage.

\begin{table}[!htbp]
\centering
\caption{Layer Specification of the Foreground-subtraction Network}
\label{tab:network-layers}
\small
\begin{tabular}{lll}
\toprule
Stage & Input $\rightarrow$ output channels & Note\\
\midrule
enc1 & $4\rightarrow128$ & input Equation~(\ref{eq:tensor-packing})\\
enc2 & $128\rightarrow256$ & $\cdots$\\
enc3 & $256\rightarrow512$ & $\cdots$\\
enc4 & $512\rightarrow1024$ & $\cdots$\\
enc5 & $1024\rightarrow2048$ & $\cdots$\\
bottleneck & $2048\rightarrow2048$ ($\times2$) & $\cdots$\\
dec1 & $4096\rightarrow1024$ & concat(bottleneck, enc5)\\
dec2 & $2048\rightarrow512$ & concat(dec1, enc4)\\
dec3 & $1024\rightarrow256$ & concat(dec2, enc3)\\
dec4 & $512\rightarrow128$ & concat(dec3, enc2)\\
dec5 & $256\rightarrow64$ & concat(dec4, enc1)\\
final & $64\rightarrow4$ & $k=15$, linear\\
\bottomrule
\end{tabular}
\tablecomments{\textwidth}{All hidden blocks are Conv1d($k=31$, stride 1, same
padding)--BatchNorm--ReLU. The sequence length is 512 throughout. Decoder
inputs concatenate the previous decoder output with the matching encoder
output.}
\end{table}

\clearpage
\section{Production Parameters}
\label{app:parameters}
\setcounter{table}{0}

Tables~\ref{tab:data-parameters}--\ref{tab:mcmc-parameters} summarize the
settings for training data generation, network training, and instrumental-noise
MCMC, respectively.

\begin{table}[!htbp]
\centering
\caption{Training-data Generation}
\label{tab:data-parameters}
\small
\begin{tabular}{ll}
\toprule
Parameter & Value\\
\midrule
Observation, cadence & $3.154\times10^7\ {\rm s}$, $15\ {\rm s}$\\
Learning band & $[2.416\times10^{-4},0.02]\ {\rm Hz}$\\
Segment length & 512 bins ($1.62\times10^{-5}\ {\rm Hz}$)\\
Focus band / factor & $[0.24,2]\ {\rm mHz}$ / $2\times$\\
Count jitter & $\pm2\sqrt{N_{\rm ref}}$ uniform\\
Bleed padding & $1.5\times10^{-5}/10^{-4}/5\times10^{-4}\ {\rm Hz}$\\
Injected $(\Aacc,\Aoms)$ & $(3\times10^{-15},8\times10^{-12})$\\
Binary generator & GBGPU, unequal-arm TDI-2.0\\
Signal batch size & 5000\\
Base random seed & 42\\
\bottomrule
\end{tabular}
\end{table}

\begin{table}[!htbp]
\centering
\caption{Network Training}
\label{tab:training-parameters}
\small
\begin{tabular}{ll}
\toprule
Parameter & Value\\
\midrule
Batch tensor & $[128,4,512]$\\
Optimizer / learning rate & Adam / $10^{-3}$\\
Gradient clipping & maximum norm 1.0\\
Precision & bfloat16 autocast\\
Loss & $\mathcal{L}_{\rm MSE}+0.15\mathcal{L}_{\rm IS}$\\
IS block size & 64 bins (8 blocks per segment)\\
Steps & $\gtrsim24000$\\
Sampler & with-replacement random\\
\bottomrule
\end{tabular}
\end{table}

\begin{table}[!htbp]
\centering
\caption{Instrumental-noise MCMC}
\label{tab:mcmc-parameters}
\small
\begin{tabular}{ll}
\toprule
Parameter & Value\\
\midrule
Window / crop / stride & 512 / 51 / 410 bins\\
Implemented likelihood & Full complex $A/E$ covariance\\
Retained posterior band & $10^{-5}$--$1.5\times10^{-2}\ {\rm Hz}$\\
Spline knots & six shared; log-spaced, not-a-knot cubic\\
Prior $\log_{10}\Aacc$ & $(-16,-13)$\\
Prior $\log_{10}\Aoms$ & $(-13,-9)$\\
Spline bound / penalties & $|y_m|<0.15$; Equation~(\ref{eq:spline-prior})\\
Walkers / steps & 32 / 2500\\
Burn-in / thinning & 600 / 15\\
Dimension & $2+6=8$\\
\bottomrule
\end{tabular}
\end{table}

\clearpage
\section*{ORCID iDs}
He Wang \url{https://orcid.org/0000-0002-1353-391X}

\bibliographystyle{raa}
\bibliography{references_final}

@article{AmaroSeoane2017,
  author        = {Amaro-Seoane, P. and Audley, H. and Babak, S. and others},
  title         = {{Laser Interferometer Space Antenna}},
  year          = {2017},
  archivePrefix = {arXiv},
  eprint        = {1702.00786},
  primaryClass  = {astro-ph.IM}
}

@article{Colpi2024,
  author        = {Colpi, M. and Danzmann, K. and Hewitson, M. and others},
  title         = {{LISA Definition Study Report}},
  year          = {2024},
  archivePrefix = {arXiv},
  eprint        = {2402.07571},
  primaryClass  = {astro-ph.CO}
}

@article{HuWu2017,
  author  = {Hu, W.-R. and Wu, Y.-L.},
  title   = {{The Taiji Program in Space for gravitational wave physics and the nature of gravity}},
  journal = {NSRev},
  year    = {2017},
  volume  = {4},
  pages   = {685}
}

@article{Ruan2020,
  author        = {Ruan, W.-H. and Guo, Z.-K. and Cai, R.-G. and Zhang, Y.-Z.},
  title         = {{Taiji program: Gravitational-wave sources in the milli-Hertz band}},
  journal       = {IJMPA},
  year          = {2020},
  volume        = {35},
  pages         = {2050075},
  archivePrefix = {arXiv},
  eprint        = {1807.09495},
  primaryClass  = {gr-qc}
}

@article{Luo2021,
  author  = {Luo, Z. and Wang, Y. and Wu, Y. and Hu, W. and Jin, G.},
  title   = {{The Taiji program: A concise overview}},
  journal = {PTEP},
  year    = {2021},
  volume  = {2021},
  pages   = {05A108}
}

@article{Luo2016,
  author        = {Luo, J. and Chen, L.-S. and Duan, H.-Z. and others},
  title         = {{TianQin: a space-borne gravitational wave detector}},
  journal       = {CQGra},
  year          = {2016},
  volume        = {33},
  pages         = {035010},
  archivePrefix = {arXiv},
  eprint        = {1512.02076},
  primaryClass  = {astro-ph.IM}
}

@article{Nelemans2001,
  author  = {Nelemans, G. and Yungelson, L. R. and Portegies Zwart, S. F.},
  title   = {{The gravitational wave signal from the Galactic disk population of binaries containing two compact objects}},
  journal = {A\&A},
  year    = {2001},
  volume  = {375},
  pages   = {890}
}

@article{Korol2017,
  author  = {Korol, V. and Rossi, E. M. and Groot, P. J. and Nelemans, G. and Toonen, S. and Brown, A. G. A.},
  title   = {{Prospects for detection of detached double white dwarf binaries with Gaia, LSST and LISA}},
  journal = {MNRAS},
  year    = {2017},
  volume  = {470},
  pages   = {1894}
}

@article{Timpano2006,
  author  = {Timpano, S. E. and Rubbo, L. J. and Cornish, N. J.},
  title   = {{Characterizing the galactic gravitational wave background with LISA}},
  journal = {PhRvD},
  year    = {2006},
  volume  = {73},
  pages   = {122001}
}

@article{CornishRobson2017,
  author        = {Cornish, N. and Robson, T.},
  title         = {{Galactic binary science with the new LISA design}},
  journal       = {JPhCS},
  year          = {2017},
  volume        = {840},
  pages         = {012024},
  archivePrefix = {arXiv},
  eprint        = {1703.09858},
  primaryClass  = {astro-ph.IM}
}

@article{Robson2019,
  author        = {Robson, T. and Cornish, N. J. and Liu, C.},
  title         = {{The construction and use of LISA sensitivity curves}},
  journal       = {CQGra},
  year          = {2019},
  volume        = {36},
  pages         = {105011},
  archivePrefix = {arXiv},
  eprint        = {1803.01944},
  primaryClass  = {astro-ph.HE}
}

@article{Karnesis2021,
  author        = {Karnesis, N. and Babak, S. and Pieroni, M. and Cornish, N. and Littenberg, T.},
  title         = {{Characterization of the stochastic signal originating from compact binary populations as measured by LISA}},
  journal       = {PhRvD},
  year          = {2021},
  volume        = {104},
  pages         = {043019},
  archivePrefix = {arXiv},
  eprint        = {2103.14598},
  primaryClass  = {astro-ph.IM}
}

@article{SylvestreTinto2003,
  author        = {Sylvestre, J. and Tinto, M.},
  title         = {{Noise characterization for LISA}},
  journal       = {PhRvD},
  year          = {2003},
  volume        = {68},
  pages         = {102002},
  doi           = {10.1103/PhysRevD.68.102002},
  archivePrefix = {arXiv},
  eprint        = {gr-qc/0308085},
  primaryClass  = {gr-qc}
}

@article{AdamsCornish2010,
  author        = {Adams, M. R. and Cornish, N. J.},
  title         = {{Discriminating between a stochastic gravitational wave background and instrument noise}},
  journal       = {PhRvD},
  year          = {2010},
  volume        = {82},
  pages         = {022002},
  doi           = {10.1103/PhysRevD.82.022002},
  archivePrefix = {arXiv},
  eprint        = {1002.1291},
  primaryClass  = {gr-qc}
}

@article{AdamsCornish2014,
  author        = {Adams, M. R. and Cornish, N. J.},
  title         = {{Detecting a stochastic gravitational wave background in the presence of a Galactic foreground and instrument noise}},
  journal       = {PhRvD},
  year          = {2014},
  volume        = {89},
  pages         = {022001},
  doi           = {10.1103/PhysRevD.89.022001},
  archivePrefix = {arXiv},
  eprint        = {1307.4116},
  primaryClass  = {gr-qc}
}

@article{CrowderCornish2007,
  author        = {Crowder, J. and Cornish, N. J.},
  title         = {{A solution to the Galactic foreground problem for LISA}},
  journal       = {PhRvD},
  year          = {2007},
  volume        = {75},
  pages         = {043008},
  doi           = {10.1103/PhysRevD.75.043008},
  archivePrefix = {arXiv},
  eprint        = {astro-ph/0611546},
  primaryClass  = {astro-ph}
}

@article{LittenbergCornish2023,
  author        = {Littenberg, T. B. and Cornish, N. J.},
  title         = {{Prototype global analysis of LISA data with multiple source types}},
  journal       = {PhRvD},
  year          = {2023},
  volume        = {107},
  pages         = {063004},
  doi           = {10.1103/PhysRevD.107.063004},
  archivePrefix = {arXiv},
  eprint        = {2301.03673},
  primaryClass  = {gr-qc}
}

@article{Lackeos2023,
  author        = {Lackeos, K. and Littenberg, T. B. and Cornish, N. J. and Thorpe, J. I.},
  title         = {{The LISA Data Challenge Radler analysis and time-dependent ultra-compact binary catalogues}},
  journal       = {A\&A},
  year          = {2023},
  volume        = {678},
  pages         = {A123},
  doi           = {10.1051/0004-6361/202347222},
  archivePrefix = {arXiv},
  eprint        = {2308.12827},
  primaryClass  = {astro-ph.IM}
}

@inproceedings{RezendeMohamed2015,
  author    = {Rezende, D. J. and Mohamed, S.},
  title     = {{Variational inference with normalizing flows}},
  booktitle = {Proc. 32nd Int. Conf. Machine Learning (ICML)},
  year      = {2015},
  pages     = {1530--1538}
}

@article{Durkan2019,
  author    = {Durkan, C. and Bekasov, A. and Murray, I. and Papamakarios, G.},
  title     = {{Neural spline flows}},
  journal   = {Advances in Neural Information Processing Systems},
  volume    = {32 (NeurIPS)},
  year      = {2019}
}

@article{Papamakarios2021,
  author  = {Papamakarios, G. and Nalisnick, E. and Rezende, D. J. and Mohamed, S. and Lakshminarayanan, B.},
  title   = {{Normalizing flows for probabilistic modeling and inference}},
  journal = {Journal of Machine Learning Research},
  year    = {2021},
  volume  = {22},
  pages   = {1}
}

@article{Du2026,
  author        = {Du, M. and Wang, P. and Luo, Z. and others},
  title         = {{Towards realistic detection pipelines of Taiji: New challenges in data analysis and high-fidelity simulations of space-borne gravitational wave antenna}},
  journal       = {SCPMA},
  year          = {2026},
  volume        = {69},
  pages         = {249501},
  doi           = {10.1007/s11433-025-2870-8},
  archivePrefix = {arXiv},
  eprint        = {2505.16500},
  primaryClass  = {gr-qc}
}

@article{Ren2023,
  author        = {Ren, Z. and Zhao, T. and Cao, Z. and Guo, Z.-K. and Han, W.-B. and Jin, H.-B. and Wu, Y.-L.},
  title         = {{Taiji data challenge for exploring gravitational wave universe}},
  journal       = {FrPhy},
  year          = {2023},
  volume        = {18},
  pages         = {64302},
  archivePrefix = {arXiv},
  eprint        = {2301.02967},
  primaryClass  = {gr-qc}
}

@inproceedings{ItakuraSaito1968,
  author    = {Itakura, F. and Saito, S.},
  title     = {{Analysis synthesis telephony based on the maximum likelihood method}},
  booktitle = {Proc. 6th Int. Congress on Acoustics},
  year      = {1968},
  pages     = {C\textendash 17}
}

@article{Fevotte2009,
  author  = {F{\'e}votte, C. and Bertin, N. and Durrieu, J.-L.},
  title   = {{Nonnegative matrix factorization with the Itakura-Saito divergence: With application to music analysis}},
  journal = {NeCom},
  year    = {2009},
  volume  = {21},
  pages   = {793}
}

@article{Whittle1957,
  author  = {Whittle, P.},
  title   = {{Curve and periodogram smoothing}},
  journal = {Journal of the Royal Statistical Society B},
  year    = {1957},
  volume  = {19},
  pages   = {38}
}

@article{LittenbergCornish2015,
  author        = {Littenberg, T. B. and Cornish, N. J.},
  title         = {{BayesLine: Bayesian inference for spectral estimation of gravitational wave detector noise}},
  journal       = {PhRvD},
  year          = {2015},
  volume        = {91},
  pages         = {084034},
  doi           = {10.1103/PhysRevD.91.084034},
  archivePrefix = {arXiv},
  eprint        = {1410.3852},
  primaryClass  = {gr-qc}
}

@article{Edwards2015,
  author  = {Edwards, M. C. and Meyer, R. and Christensen, N.},
  title   = {{Bayesian semiparametric power spectral density estimation with applications in gravitational wave data analysis}},
  journal = {PhRvD},
  year    = {2015},
  volume  = {92},
  pages   = {064011}
}

@article{TintoArmstrong1999,
  author  = {Tinto, M. and Armstrong, J. W.},
  title   = {{Cancellation of laser noise in an unequal-arm interferometer detector of gravitational radiation}},
  journal = {PhRvD},
  year    = {1999},
  volume  = {59},
  pages   = {102003}
}

@article{TintoDhurandhar2021,
  author  = {Tinto, M. and Dhurandhar, S. V.},
  title   = {{Time-delay interferometry}},
  journal = {LRR},
  year    = {2021},
  volume  = {24},
  pages   = {1}
}

@article{Vallisneri2005,
  author  = {Vallisneri, M.},
  title   = {{Synthetic LISA: Simulating time delay interferometry in a model LISA}},
  journal = {PhRvD},
  year    = {2005},
  volume  = {71},
  pages   = {022001}
}

@article{Prince2002,
  author  = {Prince, T. A. and Tinto, M. and Larson, S. L. and Armstrong, J. W.},
  title   = {{LISA optimal sensitivity}},
  journal = {PhRvD},
  year    = {2002},
  volume  = {66},
  pages   = {122002}
}

@misc{TriangleSimulator2025,
  author       = {{Taiji Data Center}},
  title        = {{Triangle-Simulator}},
  howpublished = {\url{https://github.com/TriangleDataCenter/Triangle-Simulator}},
  year         = {2025}
}

@article{CornishLittenberg2007,
  author  = {Cornish, N. J. and Littenberg, T. B.},
  title   = {{Tests of Bayesian model selection techniques for gravitational wave astronomy}},
  journal = {PhRvD},
  year    = {2007},
  volume  = {76},
  pages   = {083006}
}

@article{Katz2022,
  author        = {Katz, M. L. and Danielski, C. and Karnesis, N. and Korol, V. and Tamanini, N. and Cornish, N. J. and Littenberg, T. B.},
  title         = {{Bayesian characterization of circumbinary substellar objects with LISA}},
  journal       = {MNRAS},
  year          = {2022},
  volume        = {517},
  pages         = {697},
  archivePrefix = {arXiv},
  eprint        = {2205.03461},
  primaryClass  = {astro-ph.EP}
}

@article{Chandrasekhar1931,
  author  = {Chandrasekhar, S.},
  title   = {{The maximum mass of ideal white dwarfs}},
  journal = {ApJ},
  year    = {1931},
  volume  = {74},
  pages   = {81}
}

@misc{Nflows2020,
  author = {Durkan, C. and Bekasov, A. and Murray, I. and Papamakarios, G.},
  title  = {{nflows: normalizing flows in PyTorch},},
  year   = {2020}
}

@inproceedings{Ronneberger2015,
  author        = {Ronneberger, O. and Fischer, P. and Brox, T.},
  title         = {{U-Net: Convolutional networks for biomedical image segmentation}},
  booktitle     = {Medical Image Computing and Computer-Assisted Intervention -- MICCAI 2015, 9351, (Springer)},
  year          = {2015},
  pages         = {234--241},
  archivePrefix = {arXiv},
  eprint        = {1505.04597},
  primaryClass  = {cs.CV}
}

@article{GoodmanWeare2010,
  author  = {Goodman, J. and Weare, J.},
  title   = {{Ensemble samplers with affine invariance}},
  journal = {CAMCS},
  year    = {2010},
  volume  = {5},
  pages   = {65}
}

@article{ForemanMackey2013,
  author  = {Foreman-Mackey, D. and Hogg, D. W. and Lang, D. and Goodman, J.},
  title   = {{emcee: The MCMC hammer}},
  journal = {PASP},
  year    = {2013},
  volume  = {125},
  pages   = {306}
}

\label{lastpage}
\end{document}